\pdfoutput=1
\documentclass[10pt,aps,prd,reprint,twocolumn,superscriptaddress,floatfix,nofootinbib]{revtex4-2}
\usepackage{amsmath,amssymb}
\usepackage{bm}
\usepackage{mathrsfs}
\usepackage{graphicx}
\usepackage{dcolumn}
\usepackage{siunitx}
\usepackage{physics}
\usepackage[dvipsnames]{xcolor}
\usepackage[normalem]{ulem}
\usepackage[colorlinks=true,linkcolor=blue,citecolor=blue,urlcolor=blue]{hyperref}
\usepackage{cleveref}
\usepackage{orcidlink}

\DeclareSIUnit{\barn}{b}

\crefname{appendix}{appendix}{appendices}
\Crefname{appendix}{Appendix}{Appendices}

\newcommand{\madgraph}{\textsc{MadGraph}}
\newcommand{\madgraphNLO}{\textsc{MadGraph@NLO}}
\newcommand{\pyhf}{\textsc{pyhf}}

\begin{document}

\title{Axion-like particle searches with fully merged objects at the LHC}

\author{David Cabo-Almeida\,\orcidlink{0000-0002-7054-3030}}
\email{david.caboalmeida@uni-goettingen.de}
\affiliation{Institut f\"ur Theoretische Physik, Georg-August-Universit\"at G\"ottingen, 37077 G\"ottingen, Germany}

\author{Maximilian Detering\,\orcidlink{0009-0001-1408-8192}}
\email{maximilian.detering@kcl.ac.uk}
\affiliation{Department of Physics, King's College London, London WC2R 2LS, United Kingdom}

\author{Simon Knapen\,\orcidlink{0000-0002-6733-9231}}
\email{smknapen@lbl.gov}
\affiliation{Theoretical Physics Group, Lawrence Berkeley National Laboratory, Berkeley, CA 94720, USA}
\affiliation{Leinweber Institute for Theoretical Physics, Department of Physics, University of California, \mbox{Berkeley}, CA 94720, USA}

\date{\today}

\begin{abstract}
We investigate direct LHC probes of axion-like particles (ALP) with masses $\SI{100}{MeV} < m_a < \SI{3}{GeV}$ with a coupling predominantly to gluons. We derive new constraints from existing photon + jet data by exploiting highly boosted ALP decays to purely photonic final states. The photons are then reconstructed as a single, high-$p_T$ photon. Furthermore, we propose a new search strategy exploiting hadronic ALP decays reconstructed as exceptionally narrow, low-multiplicity jets, and project a sensitivity surpassing existing constraints from rare $B$-meson decays for masses above $\SI{1}{GeV}$.
\end{abstract}

\maketitle

\section{Introduction}

Axion-like particles (ALPs) are among the best motivated candidates for physics beyond the Standard Model (BSM). 
At the LHC, such pseudoscalars can arise as pseudo-Nambu-Goldstone bosons coupled to heavy vector-like quarks or as part of extended Higgs sectors. (See e.g.~\cite{CidVidal:2018blh,Hook:2019qoh,Knapen:2021elo,Gershtein:2020mwi} for reviews of their theoretical motivation in the context of the LHC.)
For ALPs in the 100~MeV to few GeV mass range, collider and flavour experiments provide the most stringent constraints to date, but new data and novel signatures still bear the potential to probe GeV-scale ALPs to even smaller couplings.

In this work we assume that the ALP ($a$) only couples to gluons at the UV-scale $\Lambda$, as can be the case for KSVZ-like ALPs where the SM fermions carry no PQ charge. In other words, in the UV, the model we consider is defined by the ALP mass $m_a$ and the ALP-gluon coupling
\begin{equation}
\label{eq:ALP_Lag_LowEnergy}
    \mathcal{L}_{a}
    \supset
    - \frac{1}{4} g_{agg} \, a G_{\mu\nu}^b\widetilde{G}^{b\mu\nu}
\end{equation}
with $\widetilde{G}^{b\mu\nu}=\frac{1}{2}\epsilon^{\mu\nu\rho\sigma}G^b_{\rho\sigma}$ the dual of the gluon field strength.
In the perturbative regime, couplings to quarks are generated radiatively from $g_{agg}$ at two-loop order and are negligible for direct ALP production and decays at the LHC~\cite{Bauer:2020jbp}.
An effective ALP-photon coupling ($aF\tilde F$) nonetheless arises from two-loop contributions in perturbative QCD and, at low masses, from the chiral anomaly and mixing with pseudoscalar mesons.
This allows very low mass ALPs to decay to photons, even if no direct photon coupling is present. For $m_a \gtrsim \si{GeV}$, the ALP nevertheless decays almost exclusively to hadrons, making it challenging to search for at the LHC.

For this reason most existing \cite{ATLAS:2018dfo,ATLAS:2023ian,ATLAS:2023etl,ATLAS:2020hii,CMS:2022fyt,CMS:2026knm,CMS:2023eos,CMS:2024bnt,LHCb:2025gbn,LHCb:2026jua} or proposed \cite{Jaeckel:2015jla,Knapen:2016moh,Brivio:2017ije,Bauer:2017nlg,Bauer:2017ris,CidVidal:2018blh,Ren:2021prq,Knapen:2021elo,Alonso-Alvarez:2023wni,Knapen:2026gid} low mass ALP searches at the LHC assume a direct photon coupling in addition to the gluon coupling in \cref{eq:ALP_Lag_LowEnergy}, as this enhances the $a\to \gamma\gamma$ branching ratio.
The gluon-only case in contrast is relatively under explored \cite{ATLAS:2024wxf}, which we aim to progress with this work.
Existing analysis proposals leverage $B$-decays \cite{Aloni:2018vki,Chakraborty:2021wda,Craik:2022riw,Bisht:2024alp}, displaced decays \cite{Hook:2019qoh,Gershtein:2020mwi,Ghebretinsaea:2022djg} or low track multiplicity jets \cite{deLima:2026bks}. The latter is related to our proposal, as we will comment on in \cref{sec:searching_hadronic_decays}.

\begin{figure}[t]
    \centering
    \includegraphics[width=\columnwidth]{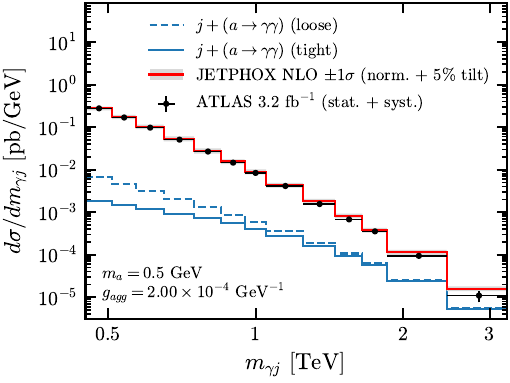}
    \caption{Photon + jet invariant-mass spectrum measured by ATLAS~\cite{ATLAS:2017xqp}, compared with the Standard Model prediction and an example ALP signal.}
    \label{fig:events}
\end{figure}
Because the ALP-gluon coupling in \cref{eq:ALP_Lag_LowEnergy} is a dimension five operator, the $gg\to g a$ cross section falls less fast with the partonic centre-of-mass energy than most SM background processes, as shown in \cref{fig:events}.
High-energy tails of kinematical distributions therefore provide a promising arena to search for ALPs~\cite{Gavela:2019cmq,Butterworth:2025szb,Knapen:2026gid}.
For low $m_a$, reconstructing the ALP is often considered challenging, as the high boost of the ALP makes it difficult to separately identify the ALP's decay products. 
Here we point out that interesting sensitivity can be obtained even if the decay products are too collimated to be resolved separately by the detectors.
First, at low masses $m_a \lesssim \SI{300}{MeV}$ the ALPs predominantly decay into two photons, which will be reconstructed as a single photon if the ALP is produced at high boost. 
The signal then appears as a continuum contribution to the jet-photon invariant mass spectrum ($m_{\gamma j}$), as shown in \cref{fig:events}. 
For larger masses, the ALP typically decays into mesons. A decay into purely neutral mesons generally also has a sizeable branching ratio into an all-photon final state, which can merge to be reconstructed as a single photon as well. ALPs decaying into charged mesons on the other hand look like extremely narrow jets with few tracks \cite{deLima:2026bks}. We use these signatures to set new limits on, or make projections respectively, for the axion-gluon coupling.
Our approach is similar in spirit to the work in \cite{Gavela:2019cmq,Butterworth:2025szb}, which considered the contribution to off-shell or invisible ALPs to SM processes. 
Instead we consider on-shell ALPs which fake a SM photon or narrow jet.

The remainder of this letter is structured as follows. In \cref{sec:merged_photons}, we discuss limits on the ALP-gluon coupling derived from ALPs decaying into collimated photons. We project the reach of a new search strategy for ALPs at the LHC based on decays into highly collimated hadrons in \cref{sec:searching_hadronic_decays}, before concluding in \cref{sec:discussion}.

\section{Merged photons from ALP decays}
\label{sec:merged_photons}
%
For ALPs coupling only to gluons, the direct decay $a\to \gamma\gamma$ dominates at low masses while above a few hundred MeV several exclusive hadronic decay channels become accessible~\cite{Aloni:2018vki}. Here, decay channels such as $a\to 3\pi^0$ and $a\to\eta\pi^0\pi^0$ can lead to purely photonic final states through the subsequent decays of the neutral mesons into photons. At large transverse momenta, $p_{T,a}\gtrsim\SI{1}{TeV}$, the photons in these decays are very collimated and may thus fake a single photon, as is well known for light pseudoscalars via $h\to aa\to4\gamma$~\cite{Dobrescu:2000jt,Draper:2012xt,Ellis:2012zp,ATLAS:2018dfo,ATLAS:2023ian}. We focus on the fully merged regime, where all decay photons fall within a single strip of the first ECAL layer and the ALP satisfies the tight photon identification (see \cref{app:merged-photons-details}).

The resulting signature is therefore that of an isolated photon recoiling against a jet. The dominant SM contribution to the background arises from prompt photon production, primarily through $qg\to q\gamma$. An additional contribution comes from jets misidentified as photons, primarily through neutral meson decays, and is suppressed by the high efficiency of photon identification and isolation requirements. In the following, we describe how we exploit this signature to derive new constraints on gluon-coupled ALPs.

\subsection{Analysis strategy}
\label{sec:analysis}
To simulate the signal, we generate events for $pp\to j+a$ with \madgraph~\cite{Alwall:2014hca} at leading order (LO) using the UFO model provided in Ref.~\cite{Brivio:2017ije}. We do not apply a $K$-factor to the signal. We have explicitly checked, using \madgraphNLO, that the ratio of the next-to-leading order (NLO) to LO cross sections is close to unity at the large $p_{T,a}$ or $m_{\gamma j}$ that drive our sensitivity. Since we are interested in purely photonic final states, we reweight the generated events by the probability that the ALP and any intermediate mesons decay before reaching the ECAL; the latter are negligible on collider length scales. The ALP lifetime is however relevant at low ALP masses, where the ALP can have a sizeable decay length~\cite{Aloni:2018vki}, potentially giving rise to displaced photon signatures.
Moreover, the multiple photons in our final state each have a large probability to convert in the detector. As multiple photon conversions within our merged photon object may compromise the identification as a photon, we conservatively assume only the fraction for which none of the photons convert as our signal. For this purpose we use the measured fraction of photons reconstructed as converted, which for the ATLAS detector ranges from approximately $\sim20\%$--$60\%$, depending on the pseudo-rapidity $\eta$~\cite{ATLAS:2018fzd}. Given the high multiplicity of photons in our signal and the large probability for photon conversion, our conservative assumption for the photon identification reduces the accepted signal by roughly an order of magnitude. Finally, we impose a tight collimation requirement on the photons based on the fine granularity of the first layer of the ECAL (see \cref{app:merged-photons-details}), which is used to discriminate between single-photon showers and those originating from multiple collimated photons. The implementation of these requirements is described in appendix~\ref{app:merged-photons-details}.

As the ALP couples to gluons at mass dimension five, the ALP signal manifests itself as a broad modification of the photon + jet invariant-mass spectrum that falls less steeply than the SM background, see \cref{fig:events}. This growing signal contribution towards larger invariant masses $m_{\gamma j}$ can be constrained, but a reliable determination of the SM background and its associated uncertainties is crucial for this analysis.

Given the available experimental data for photon + jet production, we pursue two separate analyses that differ in their treatment of the SM background. In the first, we rely on a theoretical prediction for the photon + jet events. In the second, we determine the background directly from data, relying solely on the shape of the spectrum. As we discuss below, a dedicated experimental analysis targeting this signature could substantially improve upon the sensitivity obtained here.

\subsection{Theory-driven background}
\label{sec:theory_driven}
ATLAS has reported the unfolded differential cross section for photon + jet production as a function of the photon + jet invariant mass up to $\SI{3.25}{TeV}$, based on an integrated luminosity of $\SI{3.2}{fb^{-1}}$~\cite{ATLAS:2017xqp}. The fiducial region requires an isolated photon with $E_T^\gamma>\SI{125}{GeV}$ and $|\eta^\gamma|<2.37$, excluding the barrel--end-cap transition region, and a leading jet with $p_T^{\rm jet}>\SI{100}{GeV}$, $|y^{\rm jet}|<2.37$ and $\Delta R_{\gamma j}>0.8$. We adopt the full fiducial kinematic selection of the measurement, including their requirements $|\eta^\gamma+y^{\rm jet}|<2.37$ and $|\cos\theta^*|<0.83$. Ref.~\cite{ATLAS:2017xqp} uses a JETPHOX NLO prediction of the SM cross section, which we adopt here. The associated theoretical uncertainty, dominated by the variation of the renormalisation and factorisation scales, corresponds to a band of about 20--28\% total width across the invariant--mass spectrum~\cite{ATLAS:2017xqp}. Since the ALP signal is a broad modification of the $m_{\gamma j}$ spectrum, these uncertainties must be accounted for with care. More recent NNLO calculations~\cite{Chen:2022gpk} reduce the scale-uncertainty to at most 9\%, while lowering the central prediction by 7--11\%, within the NLO uncertainty band. However, in the absence of a similarly comprehensive estimate of the theoretical uncertainties at NNLO, we retain the NLO prediction, and use the NNLO result as a guide to its shape. We parametrise these uncertainties through two nuisance parameters. The first shifts all bins coherently, by the relative half-width of the NLO band in each bin, which covers the lower NNLO prediction. The second allows the prediction to tilt linearly in $\log m_{\gamma j}$. Since the NNLO corrections vary by about 5\% peak to peak across the spectrum, we take this as the amplitude of the tilt at the ends of the measured range. We discuss the treatment of the theoretical uncertainties and the robustness of the resulting constraints in \cref{app:systematic_uncertanties}.

The resulting SM prediction and its uncertainty band are shown in red and grey in \cref{fig:events} and are in good agreement with the measured cross section shown in black. The signal prediction for a representative ALP benchmark mass and coupling is shown in blue, with the dashed line corresponding to a looser collimation criterion, see \cref{app:merged-photons-details} for details. The tight selection significantly suppresses the signal at lower $m_{\gamma j}$, where the boost of the ALP is often insufficient for its decay photons to fully merge.
The difference between the two signal predictions illustrates the potential gain in signal acceptance from optimising the photon identification criteria for merged photons, which is particularly relevant for the higher end of the $m_a$ mass range we consider.

To constrain $g_{agg}$, we construct a Gaussian likelihood using the measured differential cross section and the experimental covariance matrix provided by ATLAS, including the two nuisance parameters described above. We perform a profile-likelihood ratio test using \pyhf~\cite{pyhf,pyhf_joss}. As discussed further in \cref{app:systematic_uncertanties}, the resulting constraints are relatively insensitive to variations in the magnitude of these uncertainties and the functional form of the shape deformation.

The resulting $90\%$ CL upper limit on $g_{agg}$ is shown in blue in \cref{fig:limits}. We exclude ALP--gluon couplings down to $g_{agg} \simeq \SI{e-4}{\per\GeV}$ for masses between $0.1$--$\SI{1}{GeV}$, and $g_{agg} \simeq \SI{e-3}{\per\GeV}$ for masses above $\SI{1}{GeV}$.
At larger ALP masses, the signal acceptance decreases as increasingly large boosts are needed for the decay photons to satisfy the tight collimation requirement. The sensitivity is thus limited by the rapidly falling parton luminosities and the resulting invariant mass coverage.

\subsection{Data-driven background}
\label{sec:data_driven}
The ATLAS search for high-mass photon + jet resonances~\cite{ATLAS:2026elt} is based on a substantially larger integrated luminosity of $\SI{140}{fb^{-1}}$ at $\sqrt{s}=\SI{13}{TeV}$ and extends to larger photon + jet invariant masses beyond $\SI{5}{TeV}$.  We adopt the signal region inclusive in jet-flavour, requiring an isolated photon and a leading jet, both with $p_T>\SI{150}{GeV}$ and $|\eta|<1.37$, satisfying $|\Delta\eta_{\gamma j}|<1.6$, $\Delta R_{\gamma j}>1.0$ and a balance requirement of $(p_T^j-p_T^\gamma)/p_T^\gamma<0.5$. Since the measured spectrum is not unfolded, we additionally account for the photon identification efficiency of $78\%$ reported by ATLAS~\cite{ATLAS:2026elt}. In this analysis, the SM background is determined directly from data by fitting the invariant-mass spectrum with a smoothly falling function. ATLAS tests several candidate functions on simulated and independent data-driven background distributions, requiring the spurious signal to remain below half the statistical uncertainty on the fitted signal yield. Among the functions satisfying this criterion, ATLAS selects the one with the fewest free parameters, and we adopt this function for the inclusive signal region, given by
\begin{equation}
    f_b(x) = n_{\mathrm{bkg}}\,(1-x)^{p_0}\,x^{-p_1}, \qquad x = \frac{m_{\gamma j}}{\sqrt{s}} \, .
    \label{eq:bkg_function}
\end{equation}
Since this analysis uses event counts rather than an unfolded cross section, we construct a binned Poisson likelihood, profiling freely over the background nuisance parameters $n_{\rm bkg}$, $p_0$ and $p_1$. We further include a spurious-signal uncertainty, in analogy to ATLAS but evaluated for the ALP signal shape, using the functions with one and two additional shape parameters fitted to the data as alternative background hypotheses (see \cref{app:systematic_uncertanties}). As the background normalisation is left unconstrained, the likelihood can only exploit the shape of the measured $m_{\gamma j}$ spectrum to constrain the ALP contribution. However, a sizeable fraction of the signal can be absorbed by variations of the background shape parameters. Owing to the harder $m_{\gamma j}$  spectrum of the ALP signal, sensitivity can nonetheless be gained at large $m_{\gamma j}$, where the ALP contribution becomes increasingly hard to accommodate by a deformation of the background spectrum.

\begin{figure*}[t]
    \centering
    \includegraphics[width=0.85\textwidth,keepaspectratio]{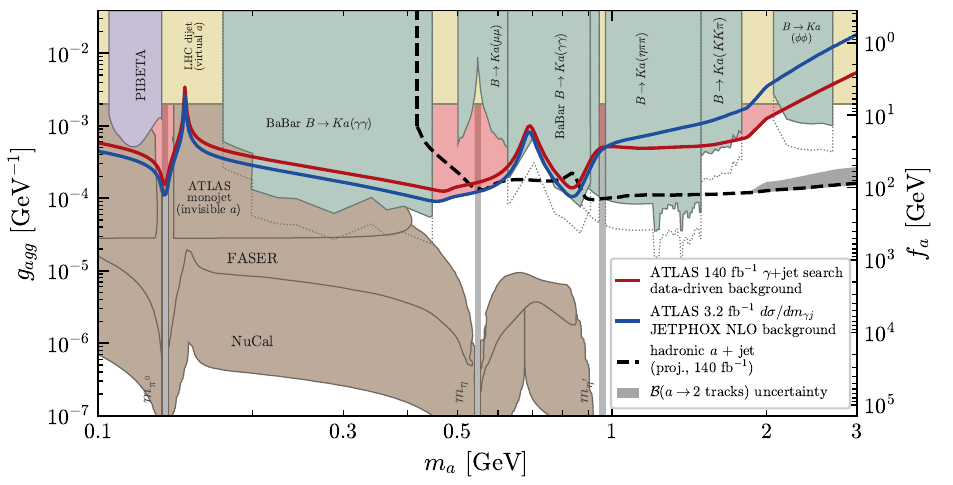}
    \caption{Constraints on the ALP-gluon coupling $g_{agg}$ as a function of the ALP mass $m_a$. 
    The right-hand axis shows the corresponding ALP decay constant, from the relation $g_{agg} \equiv \, \alpha_s/(2\pi f_a)$.
    Existing constraints from searches for long-lived ALPs are shown in brown, including the NuCal~\cite{Blumlein:1990ay} and CHARM~\cite{CHARM:1985anb} beam-dump experiments, as recast in Ref.~\cite{Jerhot:2022chi}, FASER~\cite{FASER:2024bbl}, and the ATLAS monojet search~\cite{ATLAS:2021kxv}, as recast in Ref.~\cite{Blinov:2021say} by requiring the ALP to decay outside the calorimeters.
    The constraint derived from the PIBETA~\cite{Pocanic:2003pibeta} measurement of $\pi^+\to\pi^0e^+\nu_e$ is shown in purple, following Ref.~\cite{Altmannshofer:2019pion}. In yellow, we show the constraints from inclusive jet, dijet and four-jet measurements at the LHC~\cite{ATLAS:2015xtc,ATLAS:2017ble}, as derived in Ref.~\cite{Butterworth:2025szb}. Constraints from rare exclusive $B$-meson decays are shown in green for exclusive $B\to Ka$ decays. The latter include the BaBar searches for $a\to\eta\pi\pi$, $KK\pi$~\cite{BaBar:2008rth} and $\phi\phi$~\cite{BaBar:2011vod}, as recast in Ref.~\cite{Chakraborty:2021wda}, the LHCb searches for $a\to\mu^+\mu^-$~\cite{LHCb:2016awg}, as recast in Ref.~\cite{Bisht:2024alp}, and the BaBar search for $a\to\gamma\gamma$~\cite{BaBar:2021ich}, as recast in Ref.~\cite{Bertholet:2021belle}.}
    \label{fig:limits}
\end{figure*}

The resulting $90\%$ CL upper limit on $g_{agg}$ is shown in red in \cref{fig:limits} as a function of mass. Despite these limitations, the larger luminosity and extended invariant-mass range allow the search to retain sensitivity for $m_a\gtrsim\SI{1}{GeV}$, where the sensitivity of the analysis in \cref{sec:theory_driven} was limited by the insufficient boost of the ALPs.

A dedicated experimental analysis could improve upon these constraints in several ways. At the lowest masses, the sensitivity is limited by the ALP lifetime, a regime already probed by searches for displaced decays. At masses above $m_a\simeq \SI{0.5}{GeV}$, recovering merged photons with associated conversions could strengthen our constraints by up to a factor of two without modifying the existing background, if such objects satisfy the existing photon identification criteria with an efficiency similar to unconverted ones; establishing this requires a dedicated detector-level study. Above $m_a\simeq\SI{1}{GeV}$, the tight identification becomes the main limitation. One could therefore use the shower profiles to loosen the identification criteria and increase the signal acceptance, at the expense of more background from misidentified jets. Since the ALP signal would populate the non-tight control region, alternative background estimation strategies exploiting photon isolation would need to be employed. An improvement by a factor of a few may thus be achievable at the largest ALP masses. That said, the hadronic signature proposed in the following section offers a more direct avenue for a new, more powerful analysis.

\section{Searching for hadronic ALP decays}
\label{sec:searching_hadronic_decays}
In the previous section, we derived new constraints on gluon-coupled ALPs by exploiting their decays into purely photonic final states. At larger masses, however, the sensitivity of the merged-photon search is limited by the small branching fraction into such final states and the tight requirement for photon merging. In this section, we propose a complementary search strategy based on the remaining hadronic decay channels and estimate its prospective sensitivity. For $m_a\gtrsim 3m_\pi$, a sizeable fraction of ALP decays proceeds through channels such as $a\to\pi^+\pi^-\pi^0,\,\pi^+\pi^-\gamma,\,\eta\pi^+\pi^-$~\cite{Aloni:2018vki} that include mesons stable on collider length scales, thus typically resulting in tracks and energy deposits in the hadronic calorimeter (HCAL). At first glance, the signal topology of such final states therefore resembles that of a balanced dijet event at the LHC. The jet associated with the ALP however consists only out of a handful of extremely collimated pions, kaons and/or photons and its properties are therefore very different from those of typical QCD jets. 
We will refer to this object as an ``$a$-jet'' going forward.
They more resemble a very boosted $\tau$, though they differ at truth-level by having an even number of tracks. 
Converted photons are also similar, except that the $a$-jet tends to deposit significant energy in the HCAL.

At large transverse momenta, $p_{T,a} \gtrsim \SI{1.5}{TeV}$, the particles in the $a$-jet are confined to an extremely narrow cone. In particular, the energy of a final state particle carrying an energy fraction $z = E_i / E_a$ is confined to lie within
\begin{equation}
    \Delta R \leq \frac{m_a}{2 z p_{T,a}},
\end{equation}
so only soft particles, in particular soft photons, can go wide. For example, for $m_a = \SI{1}{GeV}, p_{T,a} = \SI{1.5}{TeV}$, a particle carrying at least 1\% of the energy are bound to lie within $\Delta R \lesssim 0.03$ of the ALP momentum. Therefore, at the ATLAS detector for example, virtually the entire (neutral) energy will be deposited within the size of a single calorimeter cell in both the ECAL and HCAL.
If the ALP decay is sufficiently prompt, the charged mesons produced in these decays can result in tracks in the inner detector. A $\pi^+ \pi^-$ pair is produced at a typical angular separation of $\Delta \theta \approx m_a^2 / (4 m_\pi p_{T,a})$, and bending of the charged tracks in the magnetic field of the detector can add to the separation depending on the geometry. The charged particles should thus lie within the same narrow $a$-jet cone, while the relative separation of the tracks in the inner detector can result in both tracks being reconstructable, though lost tracks are possible.
As a robust signature, we can therefore search for balanced dijet events with one $a$-jet candidate, and require one or two tracks with high transverse momentum.\footnote{Recently, a similar proposal was made to probe models with an ALP-up quark coupling \cite{deLima:2026bks}. They require an initial-state radiation photon in the final state, in other words $pp \to \gamma a$, while we consider $pp \to g a$. We also consider much higher momenta and allow all ALP decay products to fall in single calorimeter cell.}
As we will see, the number of background events is low but rather uncertain, and we therefore perform our sensitivity estimate just with a single bin, defined by $p_{T,a} \gtrsim \SI{1.6}{TeV}$ and the selection cuts described in the paragraphs below.
Additional details can be found in \cref{app:details-ajet}.

We consider three backgrounds: \emph{i)} QCD jets with low track multiplicity that are also extremely collimated, \emph{ii)} high $p_T$ photons that convert early in the tracker and \emph{iii)} highly boosted hadronic $\tau$'s. 
We find the QCD background to be the largest, with the other two being negligible in comparison.
As QCD jets at large $p_T$ typically contain many charged tracks, the fraction of low-multiplicity jets at the required large $p_T$ is very small, e.g.\@ ATLAS~\cite{ATLAS:2019rqw} has measured a fraction of order $10^{-3}$ jets with fewer than four tracks for jets with $p_T>\SI{1.6}{TeV}$. The additional extreme collimation and isolation requirements further suppress this background, as even jets in the low-multiplicity tail can contain stray tracks or exhibit wider energy deposits from neutral particles. Conversely, very narrow jets with $\Delta R \lesssim 0.03$ rarely contain more than a few charged particles. 

To estimate the number of QCD background events passing the proposed $a$-jet selection, we make use of the ATLAS measurement of jet fragmentation~\cite{ATLAS:2019rqw} at $\SI{33}{fb^{-1}}$, to avoid relying exclusively on Monte Carlo generators in this extreme part of phase space. We rescale the measured event counts to the Run~2 integrated luminosity of $\SI{140}{fb^{-1}}$ and adopt the corresponding fiducial selection in~\cite{ATLAS:2019rqw}. We then consider the yield of jets reported with $n_{\rm ch}<4$ tracks and transverse momenta $\SI{1.6}{TeV} < p_T < \SI{2.5}{TeV}$, which is $N_{n_{\rm ch} < 4}^{\text{ATLAS}}\simeq 113$. 

We subsequently estimate the fraction of these jets that satisfy our track multiplicity cuts and, for two-track jets, a very tight, $m_a$-dependent cut on the angular separation of the tracks, see \cref{app:details-ajet}.
We compute this fraction using both Pythia~8~\cite{Bierlich:2022pfr} and Herwig~7~\cite{Bewick:2023tfi}, conservatively keeping the larger of the two predictions (Herwig).
We obtain our background estimate by multiplying this fraction by the rescaled ATLAS yield $N_{n_{\rm ch} < 4}^{\text{ATLAS}}$.
The resulting expected background yields are shown in \cref{tab:ajet-background-counts}.

For the signal, we generate $pp \to a + j$ events at leading order using \madgraph, and apply the same fiducial selection as for the background. The generated events are reweighted by the branching fractions of ALPs into the final states containing exactly two charged pions and require the ALP to decay before the innermost pixel layer in the ATLAS detector.

We require that at least one of the two charged pions is reconstructed as a track, for which we assume an 85\% efficiency. This choice is motivated by an ATLAS study on the reconstruction efficiency of extremely boosted $\rho$ mesons \cite{ATLAS:2017kyn}, see appendix~\ref{app:details-ajet} for details.

Given the uncertainties associated with the background estimate, we project the sensitivity of the $a$-jet search without performing a background subtraction. 
In other words, we use our background estimate in \cref{tab:ajet-background-counts} as an estimate of the number of observed events and allow the signal to fully account for this event rate. In practice, we project the upper limit on the ALP--gluon coupling using the classical one-sided 90\%~CL Poisson upper limit, under the assumption that we have no control over the background.

\begin{table}
    \caption{\label{tab:ajet-background-counts}
    Expected number of QCD background events $N_{\text{BG}}^{\text{QCD}}$ in the $a$-jet selection for $1.6 < p_T^{\rm jet} < \SI{2.5}{TeV}$ and at $\SI{140}{fb^{-1}}$, where the total count is $N_{n_{\rm ch} < 4}^{\text{ATLAS}}\simeq 113$.}
    \begin{ruledtabular}
    \begin{tabular}{lcccccc}
        $m_a$ [GeV] & 0.5 & 1.0 & 1.5 & 2.0 & 2.5 & 3.0 \\[2pt]
        \colrule\noalign{\vskip 2pt}
        $N_{\text{BG}}^{\text{QCD}}$ & 9.3 & 10.8 & 12.5 & 13.3 & 14.4 & 15.9 \\
    \end{tabular}
    \end{ruledtabular}
\end{table}
The resulting projected sensitivity is shown in \cref{fig:limits} in dashed black, demonstrating that the proposed $a$-jet search is sensitive to ALP--gluon couplings down to about $\SI{e-4}{\per\GeV}$ for masses above $\gtrsim \si{GeV}$, improving by an order of magnitude on our new constraints using the merged photon signature. At lower ALP masses towards the $3m_{\pi}$ threshold the sensitivity is limited by the decreasing branching ratio including charged hadronic final states and the requirement that the ALP decays sufficiently prompt. At larger masses, the decreasing reported exclusive branching ratios limit the sensitivity of the search.
The grey shaded region indicates an estimate of the theoretical uncertainty on the branching ratios of the ALP, see \cref{app:details-ajet} for details.

A dedicated experimental analysis may further refine these projections by optimising the selection criteria based on a detector-level simulation of the $a$-jets. 
Moreover, in our estimate we did not attempt to subtract the background.
While conservative as a limit setting procedure, a reliable background estimate is indispensable for the purpose of claiming a potential discovery.
In other words, one would need to devise a way to constrain the background with  quantified uncertainties from data and/or Monte Carlo.
The complication is we must model an extreme corner of phase space of the dijet process, which has the highest cross section of all SM processes. 
A simple data-driven tag-and-probe approach where one is to replace the associated jet with, e.g.\@, a photon or $Z$-boson will therefore yield insufficient statistics in the control sample.
It is not immediately obvious to us how to address this issue, and we welcome further dialogue on this subject with the experimental collaborations.

\section{Discussion}
\label{sec:discussion}
In this work, we have demonstrated the potential of exploiting highly collimated ALP decay products at the LHC, which manifest as either merged photons or narrow jets with low track multiplicity. We refer to the latter as ``$a$-jets''. Our results are summarised in \cref{fig:limits}, where the two merged-photon analyses, shown in blue and red, rely on different treatments of the SM background and set new constraints on the ALP--gluon coupling. The projected reach of the $a$-jet search, shown as a dashed black line, demonstrates the potential to probe substantially smaller ALP--gluon couplings, which is eventually limited by the theoretical predictions for exclusive ALP decay modes at larger $m_a$.

At low ALP masses, our constraints extend from the prompt-decay regime towards the regions probed by existing searches for displaced ALP decays~\cite{CHARM:1985anb,Blumlein:1990ay,Jerhot:2022chi,FASER:2024bbl}. Below the neutral pion mass, our constraints supersede those derived from PIBETA, which probes ALP--pion mixing through the decay $\pi^+\to ae^+\nu_e$~\cite{Pocanic:2003pibeta,Altmannshofer:2019pion}. During the preparation of this work, a similar analysis appeared, exploiting the same signature in the low-mass region $\SI{100}{MeV}\lesssim m_a\lesssim\SI{180}{MeV}$, where photons originate exclusively from $a\to\gamma\gamma$ decays~\cite{Blinov:2026mlx}, using a different dataset of an integrated luminosity of $\SI{139}{fb^{-1}}$~\cite{ATLAS:2023yrt}. While both analyses yield comparable constraints in this mass range, our work extends the merged-photon strategy to ALP masses of several GeV by including multiphoton final states from intermediate meson decays.

Unlike the searches discussed above, recent constraints from virtual ALP exchange in dijet production at the LHC~\cite{Butterworth:2025szb} are independent of the ALP decay mode and apply across the entire mass range considered. These constraints probe both the ALP--gluon and ALP--top-quark couplings, with the limits shown in yellow corresponding to a vanishing ALP--top-quark coupling at the UV scale.

Our constraints also compete with those derived from rare $B$-meson decays~\cite{Bertholet:2021belle,BaBar:2021ich,Chakraborty:2021wda,Bisht:2024alp} where they are available. These constraints rely on flavour-changing ALP couplings radiatively generated from the gluon interaction and are therefore sensitive to both the UV matching scale and the boundary conditions of the ALP--quark couplings. For comparison, we adopt a common matching scale of $\Lambda=\SI{1}{TeV}$, with solid (dotted) lines corresponding to the most conservative (optimistic) UV boundary conditions considered, except for the dimuon channel, for which we assume vanishing renormalised ALP--quark couplings at the matching scale. The constraints from inclusive $b\to sa$ decays~\cite{Chakraborty:2021wda,Bisht:2024alp}, although independent of the subsequent ALP decay, are not shown, as they are superseded by the dijet search mentioned above. Among the exclusive $B\to Ka$ searches shown in green, the diphoton channel $a\to\gamma\gamma$~\cite{Bertholet:2021belle} surpasses our merged-photon constraints in several mass intervals even for the conservative UV boundary conditions, whereas the other channels, $\mu^+\mu^-$~\cite{Bisht:2024alp} and $\eta\pi\pi$, $KK\pi$ and $\phi\phi$~\cite{Chakraborty:2021wda}, only do so under more optimistic UV assumptions.

While rare $B$-meson decays can thus provide stronger constraints in certain mass 
intervals, their interpretation depends on additional UV matching conditions.
Our analyses instead probe the ALP--gluon interaction directly, without relying on such assumptions. In addition, since we make no attempt to reconstruct the invariant mass of the ALP, our analysis strategy applies equally well for $m_a$ arbitrarily close to the various SM pseudo-scalar mesons (vertical grey bands on \cref{fig:limits}). Our searches are nevertheless subject to the validity of the effective description at the TeV energies probed by our analyses. As for other collider probes of the ALP--gluon coupling, this requires a sufficiently high scale $\Lambda$ of the states generating the gluon coupling, e.g.\@ $\Lambda\sim M_Q$ in KSVZ-like ALP models.
The effective scale $f_a/c_G$, related to $g_{agg}$ by $g_{agg}=\frac{\alpha_s}{2\pi}\frac{c_G}{f_a}$, can lie substantially below $\Lambda$ in UV completions with large values of the Wilson coefficient $c_G$. In practice this corresponds to a relatively large number of coloured mediator particles, just outside the reach of the current LHC bounds.

From an experimental perspective, there is considerable scope for improving the sensitivity of the merged-photon analyses. As illustrated in \cref{app:merged-photons-details}, the acceptance of the ALP signal is strongly affected by the collimation requirements associated with the tight photon identification criteria, particularly at larger ALP masses, where higher boosts are required. Moreover, our conservative treatment of photon conversions reduces the signal yield by up to an order of magnitude. Relaxing the collimation requirements, while maintaining control over the background from misidentified jets, could substantially increase the signal acceptance. These observations highlight the potential of a dedicated detector-level study of fully merged photons. Recovering events involving one or more photon conversions alone could strengthen our constraints by up to approximately a factor of two, provided that the photon identification efficiency remains unchanged.

At larger ALP masses, even with optimised photon identification at the detector level, the reduced collimation of the decay photons makes the signal increasingly difficult to distinguish from jets misidentified as photons.
In this mass regime, we propose a new search for ``$a$-jets'', which are very narrow jets with a low track multiplicity. 
We estimate that such a search would offer substantially better exclusion sensitivity than the photon-based limit.
To make a discovery, a data-driven background estimation for this search must still be developed.

\begin{acknowledgments}
MD and DCA would like to thank the LITP at UC Berkeley and the Particle Theory group at LBNL for their hospitality, where this work was carried out. We further thank Zach Marshall, Dean Robinson and Stephania Gori for insightful discussions. MD is supported through a Faculty Studentship at King's College London. DCA acknowledges funding from the European Union’s Horizon Europe research and innovation programme under the Marie Sk{\l}odowska-Curie Staff Exchange grant agreement No.~101086085 -- ASYMMETRY.
SK is supported by the U.S. Department of Energy, Office of Science, Office of High Energy Physics, under Award Number DE-AC02-05CH11231.
\end{acknowledgments}

\bibliography{references}

\appendix

\section{Details on the merged photon analysis}
\label[appendix]{app:merged-photons-details}
The constraints derived in this work rely on the ALP decay products being reconstructed as a single photon candidate in the ATLAS detector. This requires two main conditions to be satisfied. First, the photons produced in the ALP decay chain must be sufficiently collimated to form a single electromagnetic cluster that is reconstructed as a single photon. Second, the ALP and any intermediate mesons must decay before reaching the ECAL and the resulting photons must reach the calorimeter. We conservatively require that none of the photons converts and include the corresponding penalty to the signal rate, given the difficulty of reliably modelling photon identification in the presence of multiple conversions.

\begin{figure}[tbp]
    \centering
    \includegraphics[width=\columnwidth]{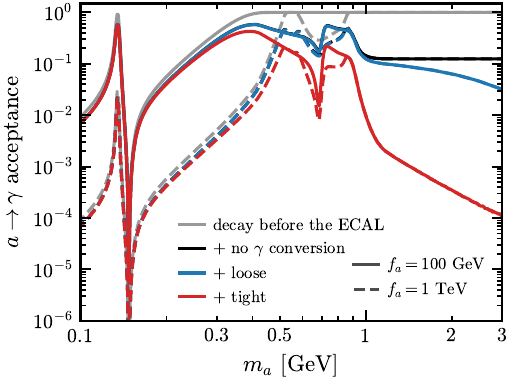}
    \caption{Acceptance of the merged photon signal arising from ALP decay as function of the mass  for $f_a=100~\mathrm{GeV}$ (solid lines) and $f_a=1~\mathrm{TeV}$ (dashed lines). The grey lines account for the requirement that the ALP and its intermediate mesons decay before reaching the ECAL, while the black lines additionally account for the probability that none of the decay photons convert. The blue and red lines further impose the loose and tight collimation requirements for the photons, respectively.}
    \label{fig:ID_efficiency}
\end{figure}

The first condition is closely related to the geometry of the ATLAS electromagnetic calorimeter. Of particular relevance for photon identification are its first two layers. The second layer, with a spatial granularity of approximately $0.025\times0.025$ in $\eta\times\phi$, collects most of the energy deposited by electromagnetic showers. The lateral shower profiles in this layer, together with the energy leakage into the hadronic calorimeter, form the basis of the loose photon identification criteria~\cite{ATLAS:2018fzd}. The first ECAL layer has a finer granularity in $\eta$, reaching approximately $0.003$ in certain regions of the detector. This allows for the discrimination between single-photon showers and those originating from multiple collimated photons, such as those produced in the decays of neutral mesons, and is additionally exploited in the tight photon identification criteria employed in both ATLAS analyses considered in this work~\cite{ATLAS:2017xqp,ATLAS:2026elt}. 

Given the complexity of the photon identification procedure, we follow Ref.~\cite{Knapen:2026gid} and approximate the ``loose'' selection by requiring $|\Delta\eta|,|\Delta\phi|<0.025$, further restricting $|\Delta\eta|<0.003$ for the ``tight'' selection. 
To assess whether the photons produced in the different ALP decay chains satisfy these requirements, we generate a sample of decay configurations in the ALP rest frame, assuming isotropic two-body decays and flat phase space for three-body decays; we find that variations of the decay distributions, such as from resonances, have a negligible impact on the signal yield. In the highly boosted regime, photons have a typical angular separation in the laboratory frame of $\Delta \theta \simeq m_a/p_{T,a}$. We determine the fraction of decay configurations satisfying the collimation requirements as a function of $p_{T,a}/m_a$ for the simulated $a+j$ final states and each ALP decay channel. The resulting acceptance is then used to reweight the generated signal events. We conservatively impose the tight selection on the maximum photon separations, irrespective of their individual energies, although photons at larger angular distances from the ALP direction are necessarily soft, $E_\gamma/E_a\lesssim(m_a/(p_{T,a}\Delta R))^2$, and may not compromise photon identification. Relaxing just this requirement for photons carrying less than 2.5\% of the ALP energy would strengthen our constraints by up to a factor of 1.4 for $m_a\gtrsim\SI{1.5}{GeV}$.

To account for the second condition of sufficiently prompt ALP decays, we reweight the generated events by the probability of decaying before reaching the ECAL. This is given by $1-\exp(-r_{\rm ECAL}m_a/(p_{T,a}c\tau_a))$ with $r_{\rm ECAL}=\SI{1.5}{m}$ for the ATLAS detector. Here, we neglect the displacement of the intermediate neutral mesons, since their decay lengths are negligible on detector scales, even at such large boosts.

Finally, the photons may convert into $e^+e^-$ pairs while traversing the detector material before reaching the ECAL. A photon converting within the tracking volume may then be reconstructed as a converted photon, which we conservatively assume to fail the identification as a single merged photon. The probability for this is given by the measured fraction $f_{\mathrm{conv}}$ of photons reconstructed as converted, $20$--$60\%$ depending on $|\eta|$~\cite{ATLAS:2018fzd}, which accounts for both the conversion and its reconstruction. For ALPs decaying within the tracking volume, all $n$ photons remain unconverted with probability $(1-f_{\mathrm{conv}}(|\eta_a|))^n$. A dedicated experimental study of these configurations, which we cannot reliably model in our recast, could assess their compatibility with the existing photon identification criteria and potentially recover a substantial fraction of the signal.

The impact of the different requirements on the photon identification efficiency is illustrated in ~\cref{fig:ID_efficiency} for two representative values of $f_a$. At low ALP masses, the efficiency is primarily determined by the ALP decay length, which increases with $f_a$, making searches for long-lived ALPs particularly complementary in this mass range. Once hadronic decay channels open up, the higher photon multiplicity further suppresses the signal, since we require that none of the photons converts. At larger ALP masses, increasingly large boosts are required for the decay photons to satisfy the collimation requirements. This leads to a significant reduction in the merged-photon acceptance, with the tight selection becoming the dominant source of efficiency loss above $m_a\simeq\SI{1}{GeV}$. In this mass range, the ALP decays promptly for both benchmark values of $f_a$, and the efficiency becomes largely independent of the coupling.

\section{Discussion of systematic uncertainties}
\label[appendix]{app:systematic_uncertanties}
Since the ALP signal leads to a broad modification of the photon + jet invariant mass spectrum, systematic uncertainties in the prediction for the SM background are particularly important. In the theory-driven approach, a fixed prediction may bias the constraints if the SM background is not accurately modelled, which we address with an appropriate treatment of the theoretical uncertainties. In the data-driven approach, the choice of fit function may similarly bias the constraints if it does not accurately describe the SM background, which we account for by including a spurious-signal uncertainty. We discuss both approaches in turn.

\begin{figure}[htbp]
    \centering
    \includegraphics[width=\columnwidth]{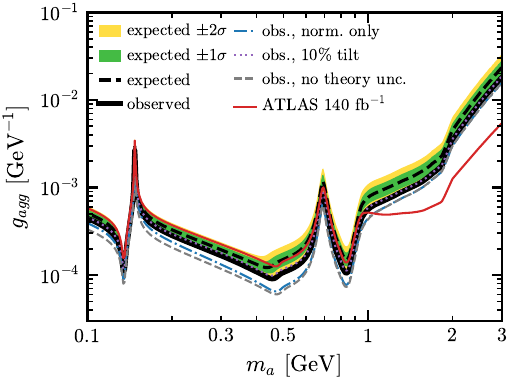}
    \caption{Observed and expected $90\%$ CL constraints on $g_{agg}$ from the ATLAS photon + jet differential cross-section measurement~\cite{ATLAS:2017xqp} with variations of the systematic uncertainties. The solid and dashed black lines show the observed and expected limit, respectively, together with the green and yellow bands indicating the $1\sigma$ and $2\sigma$ intervals. The blue, purple and grey lines show the observed constraints obtained under different assumptions on the systematic uncertainties, namely including only the normalisation uncertainty, increasing the tilt amplitude to $10\%$, and neglecting these systematic uncertainties, respectively. For comparison, the red line shows the constraint derived from the ATLAS high-mass photon + jet resonance search~\cite{ATLAS:2026elt}.}
    \label{fig:systematic}
\end{figure}

The SM prediction used in \cref{sec:theory_driven} is computed at NLO with JETPHOX and comes with a comprehensive uncertainty estimate~\cite{ATLAS:2017xqp}. However, the uncertainty band is large, with a total width of 20--28\% dominated by scale variations, and its bin-to-bin correlations are not available. More recent NNLO calculations reduce the scale uncertainties to at most 9\%, but lack a comprehensive uncertainty estimate~\cite{Chen:2022gpk}.  We therefore retain the NLO prediction and its uncertainty band, but use the NNLO corrections to guide how the uncertainties are correlated across the spectrum. These corrections lower the NLO prediction almost uniformly, by 7--11\%, suggesting that missing higher orders mainly affect the background normalisation. We thus treat the NLO band as fully correlated across bins, with a nuisance parameter $\theta_{\rm norm}$ whose amplitude $\delta_i$ is the relative half-width of the band in invariant-mass bin $i$. Since the NNLO corrections still vary by about 5\% across the spectrum, we include a second nuisance parameter $\theta_{\rm shape}$ that allows for a shape distortion. The background in bin $i$ then reads
\begin{equation}
B_i = b_i \left(1 + \theta_{\rm norm}\delta_i + \theta_{\rm shape}\epsilon x_i\right) ,
\end{equation}
where $b_i$ is the NLO prediction and $x_i$ varies linearly in $\log m_{\gamma j}$ from $-1$ to $+1$ across the measured range. We conservatively adopt $\epsilon=5\%$, which allows for a 10\% variation across the spectrum. The resulting observed and median expected constraints are shown in \cref{fig:systematic}, together with the corresponding $1\sigma$ and $2\sigma$ expected intervals. The stronger observed constraints reflect a residual deficit of the measured cross section at large photon + jet invariant masses.

To illustrate the importance of this treatment, \cref{fig:systematic} also shows the constraints under simpler assumptions. Neglecting theoretical uncertainties, i.e.\@ fixing the background to the NLO prediction, yields stronger observed constraints than our full treatment. This does not necessarily imply a genuine gain in sensitivity. The prediction overshoots the data at large invariant masses, where the ALP signal is enhanced. The stronger constraints may thus reflect a mismodelling of the background. A similar effect occurs when only normalisation uncertainty is included, since an overall shift of the spectrum cannot accommodate the deficit at large invariant masses without worsening the agreement at lower ones.

Once both nuisance parameters are included, the constraints are robust against variations of our prescription. Doubling the tilt amplitude has little impact on the constraints, as illustrated in \cref{fig:systematic}. Parametrising the tilt linearly in $m_{\gamma j}$ rather than $\log m_{\gamma j}$, or introducing an additional deformation of the form $\log^2 m_{\gamma j}$ modifies the constraints by at most approximately 10\%. This robustness arises because the nuisance parameters are common to all bins. They are largely fixed by the precise data at lower invariant masses, which effectively act as a control region, rather than by their assumed amplitudes. This in turn determines the background at large $m_{\gamma j}$, where the relative ALP contribution is largest.

Overall, the NNLO corrections support our treatment of the NLO uncertainties, and the resulting constraints are stable against reasonable variations of their amplitude and shape. In contrast, neglecting these uncertainties, or including only the normalisation, can lead to overly optimistic constraints. By including both normalisation and shape uncertainties, we therefore obtain robust constraints in the theory-driven approach.

The data-driven approach does not rely on a theory prediction, but its constraints depend instead on the assumed background function. ATLAS validated the nominal function in \cref{eq:bkg_function} for resonant signals~\cite{ATLAS:2026elt}, whereas our signal is a broad continuum and can more easily be mimicked by a mismodelling of the background. To quantify this effect, we consider two more flexible functions,
\begin{equation}
f_b^{\rm alt}(x) = n_{\mathrm{bkg}}\,(1-x)^{p_0}\,x^{-p_1-p_2\log x-p_3\log^2 x},
\end{equation}
with either $p_3=0$ or both $p_2$ and $p_3$ free. The additional logarithmic terms allow for a slow variation of the spectral slope, as expected from the running of $\alpha_s$ and of the parton densities.

Background-only fits of these functions to the data provide two Asimov datasets, which we fit with the nominal function plus the ALP signal. The larger absolute signal yield defines the spurious signal, which enters the likelihood as an additional signal contribution with a unit Gaussian constraint~\cite{ATLAS:2026elt}. This changes the limits by less than 1\%, so our results are insensitive to the choice among these functions. For comparison, the result of this analysis is shown in red in \cref{fig:systematic}.

Since the two approaches determine the background in different ways, their broad agreement emphasises the robustness of our analysis.

\section{Details on the proposed \emph{a}-jet search}
\label[appendix]{app:details-ajet}

\subsection{Detector considerations}
\label[appendix]{app:detector-considerations}
In this section we discuss the expected detector response to $a$-jets arising from the decays to $a\to \pi^+\pi^-\gamma$, $a\to \pi^+\pi^-\pi^0$ or $a\to \pi^+\pi^-\eta$.
The $\pi^+\pi^-$ are produced at a typical angular separation of $\Delta R \simeq 10^{-3}$ for a benchmark ALP mass of $\SI{1}{GeV}$ and transverse momentum of $\SI{1.5}{TeV}$. For centrally ($\eta = 0$) produced ALPs decaying before the insertable B-layer (IBL), the charged particles therefore typically share clusters in the pixel detector, while their increasing spatial separation at larger radii together with magnetic bending can allow them to be resolved in the semiconductor tracker (SCT). ATLAS studies of track reconstruction in dense environments~\cite{ATLAS:2017kyn} consider the similar case of highly boosted $\rho^0\to\pi^+\pi^-$ decays and demonstrate that individual track reconstruction efficiencies are above 85\% up to the $\rho$ transverse momenta of $p_{T,\rho} = \SI{1}{TeV}$. Motivated by these efficiencies, we therefore accept events with one or two reconstructed tracks 
without a requirement on the total reconstructed charge, with 85\% efficiency.

\subsection{Event selection}
\label[appendix]{app:event-selection}
The most effective discriminator between $a$-jets and QCD jets is their angular extent. For $a$-jets, this is determined by the ALP mass and decreases with transverse momentum, motivating an analysis at large $p_T$. To allow for a data-driven estimation of the expected background yield, we adopt the fiducial selection of the ATLAS jet fragmentation measurement~\cite{ATLAS:2019rqw} of charged particle multiplicities ($n_{\text{ch}}$). The fiducial region requires two leading jets within $\abs{\eta} < 2.1$ and to satisfy the transverse momentum balance requirement $p_{T,1}/p_{T,2}<1.5$. For our analysis, we require one or two tracks in the $a$-jet candidate and transverse momenta in the range $p_T\in[1.6,2.5]~\mathrm{TeV}$, which are provided in the associated HEPData record.

We further require the $a$-jet candidate to contain either one track, or two tracks satisfying the collimation criterion
\begin{equation}
\Delta R_{12}<\max\left\lbrace\frac{m_a^2}{2m_\pi p_{T,a}},\, 10^{-3}\right\rbrace,
\label{eq:collimation-requirement}
\end{equation}
where we impose a lower bound of $10^{-3}$ on the allowed maximal angular separation to account for the finite angular resolution of the tracker. 
This cuts on the QCD background while it is automatically satisfied for $a$-jets.

The event is triggered by the recoiling jet. By the balance requirement it has $p_T > 1~\mathrm{TeV}$, well above the thresholds of the single-jet triggers, so the event is recorded with full efficiency, whatever the properties of the $a$-jet.

\subsection{Background estimation}
\label[appendix]{app:background-estimation}
We estimate the QCD background by extracting the fraction of jets with $n_{\rm ch}<4$ from the unfolded charged-particle multiplicity distributions provided by ATLAS~\cite{ATLAS:2019rqw} and multiply these by the measured jet yields in the two respective $p_T$ bins of $\left[1.6, 2.0\right] \si{TeV}$ and $\left[2.0, 2.5\right] \si{TeV}$~\cite{ATLAS:2019rqw}. 
Although the jet yields are reported at detector level, we assume that they approximately correspond to those at particle level where the multiplicity fractions are reported, since the jet energy scale is calibrated to the latter. Rescaling the resulting yield from the integrated luminosity of $\SI{33}{\per\femto\barn}$ used in the ATLAS measurement to $\SI{140}{\per\femto\barn}$, we obtain a total of approximately $N_{n_{\rm ch} < 4}^{\text{ATLAS}}\approx113$ events containing a jet with $n_{\rm ch}<4$ and transverse momentum $\SI{1.6}{TeV} < p_T < \SI{2.5}{TeV}$.

The ATLAS jet fragmentation measurement did not bin sufficiently finely in $n_{\text{ch}}$ and did not provide information on the angular separation between individual tracks.
We must therefore rely on Monte Carlo simulations to estimate the fraction of jets with low track multiplicity that satisfy our additional collimation requirement in \cref{eq:collimation-requirement}. 
We use simulations to calculate the following quantities for jets within the kinematic regime laid out above:
\begin{enumerate}
    \item $N_{n_{\rm ch} = 1}^{\text{MC}}$: The number of jets with 1 charged particle with $p_T> 0.5$ GeV.
    \item $N_{n_{\rm ch} = 2}^{\text{MC}}$: The number of jets with 2 charged particles with $p_T> 0.5$ GeV, that also satisfy the constraint in \cref{eq:collimation-requirement}.
    \item $N_{n_{\rm ch} < 4}^{\text{MC}}$: The number of jets with less than 4 charged particles with $p_T> 0.5$ GeV.
\end{enumerate}
The rescale factor is then defined as
\begin{equation}
    \epsilon_{\rm coll} = \frac{N_{n_{\rm ch} = 1}^{\text{MC}}+N_{n_{\rm ch} = 2}^{\text{MC}}}{N_{n_{\rm ch} < 4}^{\text{MC}}}.
\end{equation}
To account for the generator dependence of this fraction, we calculate this with both Pythia~8 and Herwig~7 and retain the larger of the two predictions (Herwig). About 2/3 of the contribution comes from the $N_{n_{\rm ch} = 1}^{\text{MC}}$ category. The predicted background from QCD is then estimated as
\begin{align}
N_{\text{BG}}^{\text{QCD}}=&N_{n_{\rm ch} < 4}^{\text{ATLAS}} \times \epsilon_{\rm coll}\\
=&N_{n_{\rm ch} < 4}^{\text{ATLAS}} \times \frac{N_{n_{\rm ch} = 1}^{\text{MC}}+N_{n_{\rm ch} = 2}^{\text{MC}}}{N_{n_{\rm ch} < 4}^{\text{MC}}},   
\end{align}
which is what is reported in \cref{tab:ajet-background-counts}. The $m_a$ dependence is entirely due to the $N_{n_{\rm ch} = 2}^{\text{MC}}$ track category, through \cref{eq:collimation-requirement}.

The photon conversion background is estimated as follows: We compute the $pp\to \gamma j$ rate for $p_T>\SI{1.6}{TeV}$ and $|\eta|<2.1$, and multiply this with the probability of the photon converting in or before the last layer of the pixel detector. For 140 $\text{fb}^{-1}$, this gives $\sim 6$ events before analysis cuts.  
We assume this can be reduced to $<1$ event by cutting on the ratio of the energy deposits in the ECAL over those in the HCAL and/or requirements of hits in the innermost pixel layers.
The high photon identification efficiency measured by ATLAS at large transverse momenta~\cite{ATLAS:2018fzd} suggests that a photon rejection of this order is feasible.
While charged particles from ALP decays are expected to deposit energy in the HCAL and thus pass such a veto, the signal acceptance and veto efficiency depend on the detector response to the $a$-jet. This would have to be assessed in a detector-level study.

Finally, we calculate the $pp\to \tau^+\tau^-$ rate, subject to a cut $p_T>\SI{1.6}{TeV}$ and $|\eta|<2.1$ and multiply with the $\tau$ branching ratio to hadrons. This results in 0.2 expected events in the 140 $\mathrm{fb}^{-1}$ dataset, before applying any analysis cuts. We therefore neglect this background.

\subsection{Signal rate}
We generate $pp \to a + j$ events at LO using \madgraph, interfaced with Pythia~8 in the A14 tune for parton showering.  Further, we apply the fiducial selection as described in \cref{app:background-estimation}. The showering is required to quantify the signal acceptance since underlying-event signatures  introduce additional tracks or energy deposits that cause the signal to fail the selection cuts. This reduces the signal event count to approximately $60\%$, though we note that raising the track threshold from $p_{T}>\SI{0.5}{GeV}$ to $p_T>\SI{2}{GeV}$ restores essentially the entire signal. For our sensitivity estimate we however choose to stay as closely as possible to the cuts used in \cite{ATLAS:2019rqw}. An analysis by the experimental collaboration would not be bound by this restriction and can therefore achieve a higher signal efficiency.
We assume unit trigger efficiency on the recoiling jet~\cite{ATLAS:2019rqw}.

To model the ALP decays, we use the total and exclusive decay widths provided by Ref.~\cite{Aloni:2018vki}. We only include decay chains resulting in exactly two charged pions, accounting for decays of intermediate neutral mesons. The $a+j$ events are reweighted by the corresponding branching ratio and probability of the ALP decaying before the innermost pixel layer, $P_{\rm dec} = 1 - \exp\left( -r_{\rm IBL} m_a/(p_{T,a}c\tau_{a}) \right)$ with $r_{\rm IBL} = \SI{33.25}{\milli\m}$ for the ATLAS detector~\cite{ATLAS:2017kyn}. As discussed in \cref{sec:searching_hadronic_decays}, the charged tracks automatically satisfy the collimation requirement \eqref{eq:collimation-requirement}.

At larger ALP masses, an increasing number of hadronic decay channels becomes accessible that are not included in Ref.~\cite{Aloni:2018vki}, where the total width above $m_a\simeq\SI{1.8}{GeV}$ is instead given by the inclusive $\Gamma(a\to gg)$.
More recent treatments do not close this gap: Ref.~\cite{Balkin:2025enj} revisits the exclusive channels in a covariant framework and still leaves a large fraction of $\Gamma(a\to gg)$ unaccounted for, while Ref.~\cite{Ovchynnikov:2025gpx} finds exclusive widths well below those of Ref.~\cite{Aloni:2018vki} above $m_a\sim\SI{1}{GeV}$. 
This highlights the $\mathcal{O}(1)$ theoretical uncertainties that still exist in this regime.

We perform the following concrete procedure to estimate the branching ratio to two tracks: The channels covered by Ref.~\cite{Aloni:2018vki} are taken from that work over the entire mass range.
For the remaining width, we estimate only the fraction $f$ that yields exactly two charged mesons, by hadronising $a\to gg$ with Pythia~8~\cite{Bierlich:2022pfr} and removing final states forbidden by the ALP quantum numbers or already included in Ref.~\cite{Aloni:2018vki}.
The Pythia events are grouped by hadron content, irrespective of charge, and each group is rescaled so that, at $m_a=\SI{2.984}{GeV}$, its charge states measured in $\eta_c(1S)$ decays~\cite{ParticleDataGroup:2024cfk} are reproduced. Decay channels without reported $\eta_c$ branching ratios are not rescaled. These weights are held fixed in $m_a$, so that Pythia provides the mass dependence and the split between charge states within each group.

\begin{figure}[tbp]
    \centering
    \includegraphics[width=\columnwidth]{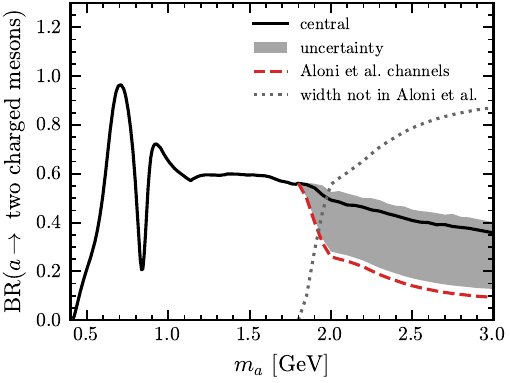}
    \caption{Branching ratio of the ALP into exactly two charged mesons. Above $m_a\simeq\SI{1.8}{GeV}$, the width not covered by Ref.~\cite{Aloni:2018vki} (dotted) is estimated as described in the text, giving the central value (solid) and its uncertainty (grey band). The dashed red line reports the exclusive channels of Ref.~\cite{Aloni:2018vki} alone.}
    \label{fig:BR_plot}
\end{figure}

We show the estimated branching ratios in \cref{fig:BR_plot}. The central value uses the default Pythia settings. The upper edge of the uncertainty band is the largest value found over 12 variations of the string-fragmentation parameters, each recalibrated, and variations of the $\eta_c$ inputs within their errors. For the lower edge, Pythia is not used: $f$ is taken as the two-charged-meson fraction of the measured $\eta_c$ channels (at the lower $1\sigma$ limits) alone, with unmeasured channels assumed to give none, and held constant in $m_a$.

\end{document}